\documentclass[10pt,sigconf,letterpaper,nonacm]{acmart}
\usepackage{graphicx}
\usepackage{makecell}
\usepackage{xcolor}
\usepackage[T1]{fontenc}
\usepackage{enumitem}
\usepackage{subcaption}
\usepackage{pifont}
\usepackage{placeins}

\newcommand{\parahead}[1]{\vspace{0.01in}\noindent\textbf{#1.}\hspace{0.05em}}

\title{What Speed Tests Miss: Measuring RTC Performance Across Global Access Networks}

\date{}

\author{Bashayer Alharbi}
\affiliation{%
  \institution{University of Colorado Boulder}
  \city{Boulder}
  \state{CO}
  \country{USA}}

\author{Eric Keller}
\affiliation{%
  \institution{University of Colorado Boulder}
  \city{Boulder}
  \state{CO}
  \country{USA}}

\author{Kyle Jamieson}
\affiliation{%
  \institution{Princeton University}
  \city{Princeton}
  \state{NJ}
  \country{USA}}

\author{Oliver Michel}
\affiliation{%
  \institution{Princeton University}
  \city{Princeton}
  \state{NJ}
  \country{USA}}

\begin{document}

\begin{abstract}
    Internet speed tests are built around bulk transfers and report peak throughput and latency, but applications such as real-time communication (RTC) (e.g., video conferencing) need moderate yet stable bandwidth and low latency with minimal jitter. Existing speed tests do not capture such fine-grained network dynamics that have consequences for RTC quality. Assessing how well a network supports these applications, therefore, today, requires running the application itself, which is impractical for end users and demands complex setups for researchers, so existing studies are limited to specific applications and rarely run longitudinally. We present RTC Speed Test, a lightweight speed-test tool that reproduces real RTC behavior with synthetic video traffic and estimates quality-of-experience (QoE) metrics, including resolution, delay, and freezes, from packet-level observations. Because it needs no browser, camera, or user interaction, it runs unattended on existing measurement infrastructure (e.g., Ark). We deploy RTC Speed Test on 55 nodes in 20 countries across fixed broadband, 5G, and Starlink networks, collecting more than 45,000 sessions over six weeks. Our results show that (i) speed-test results and RTC performance can diverge sharply on the same link, underscoring the need for tailored measurement systems, and (ii) RTC applications exhibit a long tail of poor performance in practice.
\end{abstract}

\maketitle

\section{Introduction}
\label{sec:intro}

\begin{figure}[t]
   \centering
   \includegraphics[width=\columnwidth]{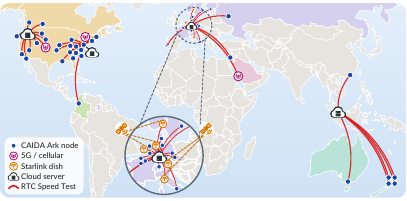}
   \vspace{-5mm}
   \caption{Global deployment of RTC Speed Test across 55 residential vantage points in 20 countries.}
   \label{fig:global_dep}
   \vspace{-5mm}
\end{figure}

Users often experience poor quality in video calls, especially over wireless networks~\cite{yi:domino,baltaci:real-time-video-cell}.
A lightweight tool that estimates how a video call would perform, without running a real one, would help them determine whether their network is the cause of the problem or whether their connection is suitable for an important video conference.
Researchers face a similar problem: the only way to collect comprehensive measurements of video-conferencing applications is to run the applications themselves.
This often requires complex measurement setups, including instrumented clients, screen capture, heavyweight media stacks, and user interfaces.
While such setups are the most comprehensive approach to measure application performance, this complexity has limited existing measurement studies in scale and scope: they typically involve manual steps, run in a lab or on a handful of clients with sufficient compute resources, and cover short time periods and specific network environments~\cite{macmillan:perf-video-conferencing,chang:can-you-see-me,yi:domino,fries:stars}.
Even larger-scale studies require considerable deployment effort~\cite{varvello:vca-performance-in-wild}.

Internet speed tests (e.g., Ookla~\cite{speedtestnet}, Fast.com~\cite{fastcom}) are widely used to measure Internet connection performance.
They give end users a simple way to assess their download and upload speeds and latency.
These tests typically saturate the link with bulk TCP transfers to measure peak throughput~\cite{macmillan:ookla-ndt7, feamster:internet-speed-measurement}.
The performance of such transfers is determined by average throughput over the transfer; they are generally less sensitive to transient variations in delay.
Interactive applications such as video conferencing and cloud gaming, collectively real-time communication (RTC) applications, have different requirements: moderate but sustained capacity and low, stable latency throughout a session~\cite{macmillan:perf-video-conferencing, michel:passive-measurement-zoom, chang:can-you-see-me, choi:zoom-session-quality}.
Because speed tests report values aggregated over the transfer, they typically do not capture short-term dynamics such as transient latency inflation or capacity drops.
Such short-term effects matter less for bulk transfers, but they can substantially degrade the Quality of Experience (QoE) of RTC applications, for example through video freezes or reduced resolution.

In this paper, we ask whether we can design a speed-test-like tool that accurately estimates the performance a user can expect from an RTC application without running the application itself.
Such a tool should be about as simple to run as a ping.
Researchers could launch it with a single command on existing measurement platforms, and the same design could serve end users as a browser-based application over, e.g., WebTransport~\cite{w3c:webtransport}.
More importantly for the research community, it could be deployed on existing large-scale measurement platforms.
These platforms offer some programmability but cannot run full applications, such as headless browsers, complex encoders, or heavyweight media stacks.
Examples of such platforms are CAIDA's Archipelago (Ark)~\cite{ark,luckie:active-mux} and LEOScope~\cite{leoscope}.
Their nodes are deployed around the world, with a significant presence in residential and campus networks rather than only in data centers.
They also span many access network types, including FTTH, DSL, cable, 5G, and LEO satellite.
Running long measurement campaigns on these platforms would enable truly large-scale, longitudinal studies of RTC performance.

Toward this goal, we present \textbf{RTC Speed Test}, a lightweight real-time communication speed test that goes beyond measuring network throughput to estimate video call performance.
The tool estimates QoE-related metrics, including video bitrate and resolution, frame rate, jitter-buffer delay, and freezes in two steps.
First, instead of running a full RTC stack, we generate packet-level traffic patterns that resemble real video traffic~\cite{rfc8593} and use WebRTC's production GCC controller~\cite{carlucci:gcc}, pacer, and active probing logic to reproduce how a real call adapts to network conditions.
Second, we replay the receiver's packet logs through a video timing simulator to estimate playback metrics without decoding actual video.
Beyond large-scale longitudinal measurement, such a lightweight design also opens a path toward autonomous, AI-driven discovery of performance problems~\cite{doe:genesis-mission}.
For example, a reinforcement learning agent could search over traffic patterns and network conditions to identify performance corner cases that fixed measurement campaigns would miss.

Our measurements show that speed test results and RTC performance commonly disagree on the same access link.
For example, some sessions experience estimated freezes even when measured throughput exceeds our 4 Mbps sending cap.
To understand why, we examine GCC's internal decisions and how delay variation and loss affect its rate adaptation, and compare how the same controller behaves across access technologies.
Across 628 experiments on three access networks, in which we ran iperf3 immediately before and Ookla immediately after each RTC Speed Test run, the RTC target rate often stays well below the 4\,Mbps cap, while both speed tests report substantially higher rates.
More importantly, even when the RTC target reaches the cap and both speed tests report at least 4\,Mbps, calls still frequently freeze due to short-term delay variation.

Finally, we deploy RTC Speed Test on CAIDA Ark, LEOScope, and some additional cellular vantage points, covering 55 nodes in 20 countries on five continents across fixed broadband, cellular, and Starlink (Figure~\ref{fig:global_dep}).
Over about six weeks, we run a 3-minute session every hour to a nearby cloud server, collecting 45,993 sessions and about 2,300 hours of measurement.
Most sessions perform well, but about 8\% experience substantially degraded video quality and unstable performance.
Problems are much more frequent on cellular and LEO networks than on fixed broadband, and the underlying issues differ across access technologies.
For example, cellular often experiences sustained rate reductions and elevated buffering delay, while on Starlink short delay spikes can interrupt playback without lasting rate reductions.

We will make our source code available upon publication.

\section{Background}
\label{sec:background}

\parahead{WebRTC}
WebRTC is the most widely used open-source framework for video conferencing, and RTC Speed Test adopts its logic.
It runs in all major browsers~\cite{w3c:webrtc}, underlies platforms such as Google Meet~\cite{macmillan:perf-video-conferencing}, and ships as a library.

\parahead{Media Transport}
Before media flows, WebRTC negotiates parameters with the Session Description Protocol (SDP).
Interactive Connectivity Establishment (ICE) finds a path through Network Address Translators (NATs) and firewalls.
Media is then sent as Secure Real-time Transport Protocol (SRTP) packets, typically over UDP, and the receiver returns SRTP Control Protocol (SRTCP) feedback~\cite{rfc8834}.

\parahead{Google Congestion Control}
Google Congestion Control (GCC) is an open-source congestion control algorithm (CCA) and the default CCA in libwebrtc~\cite{carlucci:gcc}.
It adjusts the target bitrate from RTCP transport feedback reporting packet arrival times and loss.
GCC has three components: a delay-based estimator, a loss-based estimator, and a pushback controller.

First, the delay-based estimator infers queuing delay from the one-way delay trend, comparing how far apart packet groups arrive with how far apart they were sent.
A trendline filter compares the slope of the accumulated delay variation against an adaptive threshold to classify the network as overuse (rising delay), underuse (falling delay), or normal~\cite{carlucci:gcc,webrtc-src}.
On overuse, GCC reduces its delay-based estimate to 85\% of the acknowledged bitrate, then recovers more slowly by increasing it additively.
Delay variations unrelated to congestion can also trigger overuse and reduce the estimate~\cite{yi:domino,fries:stars}.
Second, the loss-based estimator uses a likelihood-based model to estimate available bandwidth from recent packet loss.
The target rate is the lower of the two estimates, clamped to minimum and maximum rates~\cite{webrtc-src}.
Third, the target bitrate does not always equal the rate at which frames are produced: GCC also bounds queue buildup with a congestion window (cwnd), calculated from the target bitrate and recent minimum feedback RTT.
When more bytes are in flight than the cwnd allows, the pushback controller reduces the encoder rate without changing GCC's target rate, which can cause frames to be dropped~\cite{webrtc-src}.

\parahead{Jitter Buffer}
At the receiver, WebRTC buffers incoming video frames before playback to absorb variations in arrival times, and the video freezes if the next frame is not ready.
A longer buffer reduces this risk but adds end-to-end delay~\cite{yi:domino}, so it should stay small when conditions are stable and grow with jitter.
The buffer estimates the delay needed from variations in frame arrival times and sizes, to avoid mistaking larger frames for jitter.
With retransmissions, it may also add delay based on the RTT so missing packets can arrive~\cite{webrtc-src}.
Thus, even at a high sending rate, late or missing frames can cause freezes or lower the frame rate.

\section{Motivation}
\label{sec:motivation}

Today, there is a gap in performance measurement tools for resource-sensitive applications that affects both application users and researchers.
For users, it is hard to assess how well their network supports a specific application, such as a video call (\S\ref{ssec:motivation:limitations}).
For researchers, running resource-demanding applications at scale requires complex setups, which limits how many vantage points and how long a study can run (\S\ref{ssec:motivation:scale}).
We will now motivate our work from these two angles.

\subsection{Limitations of Existing Speed Tests}
\label{ssec:motivation:limitations}

\begin{figure*}[t]
    \centering
    \begin{subfigure}[t]{0.33\textwidth}
        \centering
        \includegraphics[width=\linewidth]{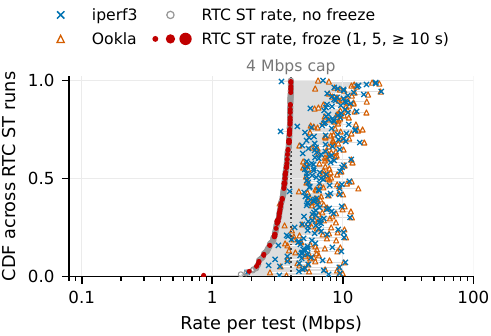}
        \caption{5G Jeddah, Saudi Arabia, uplink}
        \label{fig:paired-cdf-5g-1}
    \end{subfigure}
    \hfill
    \begin{subfigure}[t]{0.33\textwidth}
        \centering
        \includegraphics[width=\linewidth]{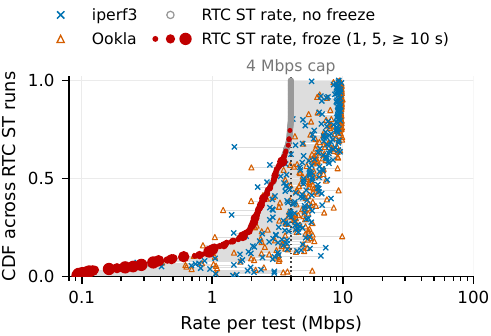}
        \caption{5G Boulder, CO, USA, uplink}
        \label{fig:paired-cdf-5g-2}
    \end{subfigure}
    \hfill
    \begin{subfigure}[t]{0.33\textwidth}
        \centering
        \includegraphics[width=\linewidth]{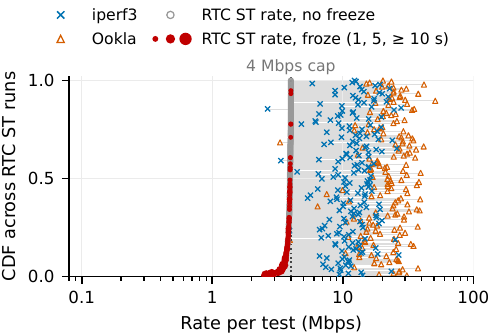}
        \caption{LEO Delft, Netherlands, uplink}
        \label{fig:paired-cdf-leo}
    \end{subfigure}
    \vspace{-3mm}
    \caption{Conventional speed tests vs.\ RTC Speed Test calls. Each row is one call, sorted by mean GCC target, paired with the iperf3 run to the same server about 1\,min before it and the Ookla run to its nearest server right after it.}
    \label{fig:paired-cdf}
\end{figure*}

Existing speed test tools (e.g., Ookla or Fast.com) are limited in two fundamental ways.
First, they are not designed to measure applications with specific demands (e.g., stable, low latency) and application-specific control loops (e.g., rate control), such as real-time communication (RTC).
Rather, they measure aggregate throughput for bulk-transfer workloads, typically using 15--20 saturating TCP flows~\cite{narayanan:5g-in-wild}, and offer no control over the workload, so their results say little about fine-grained RTC performance or the network behavior that governs it.
Similarly, their latency measurements are averaged over flows and several seconds, and do not capture jitter or other fine-grained behavior that can cause latency inflation and, ultimately, QoE degradation in RTC applications.
Second, existing speed tests do not connect network measurements to the experience a user is likely to have.
This is effectively a gap between Quality of Service (QoS) and Quality of Experience (QoE).
Raw throughput may suffice for judging a file download, but not for RTC, where quality depends on how the application experiences the network.
Consequently, a network that looks healthy by speed-test standards can still deliver a poor RTC experience.
What is needed is a way to bridge network-level and application-level metrics, even if the latter are only estimated.

To illustrate this point, we compared a standard speed test (Ookla), iperf3, and the target bitrate computed by RTC Speed Test on three networks: a 5G node in Jeddah, Saudi Arabia, a 5G node in Boulder, CO, USA, and a LEO satellite node in Delft, Netherlands.
For each location, we ran the three tools back-to-back.
Figure~\ref{fig:paired-cdf} shows the results as paired CDFs.
The gray or red circles show a CDF of RTC Speed Test estimated throughput, with each point corresponding to one experiment.
Each point is paired with an iperf3 (blue crosses) and an Ookla measurement (orange triangles).
The RTC Speed Test target rate is capped at 4\,Mbps (vertical dashed line).
A gray, empty circle marks a run without a video freeze, and a red, filled circle marks a run with one; the circle size indicates the freeze duration (see legend).
\footnote{Section~\ref{sec:speed-test} explains how RTC Speed Test measures video freezes and why its measurements are a faithful depiction of real RTC performance.}

We find that speed-test results and RTC Speed Test results can diverge sharply on the same access link.
First, Ookla reports the highest throughput at all three nodes, which is expected since it selects a nearby, high-capacity server.
Second, and more importantly, iperf3 is not a clear indicator of the RTC performance a user would experience, which again holds at all three nodes.
In several calls, the RTC target rate falls below the 4~Mbps cap even though iperf3 reports throughput well above it.
Last, freezes also occur even when all three measurements report high throughput.
This is most visible at the LEO node (Fig.~\ref{fig:paired-cdf-leo}), where the median iperf3 and Ookla results are 11.9 and 23.5~Mbps, respectively, and the RTC target rate is 3.9~Mbps.
All three are at or above the cap in 136 of 193 calls, yet 36 of these (26\%) freeze, with a median frozen time of 0.4~s, and a maximum of 1.2~s.
We believe this reflects the frequent reconfigurations of the LEO satellite link, which cause sudden delay changes that do not necessarily reduce the rate much but still disrupt playback through freezes.
We explain this effect in more detail in \S\ref{ssec:results:leo}.

\subsection{Challenges in Measuring RTC Performance at Scale}
\label{ssec:motivation:scale}

Measuring RTC performance is also difficult for researchers.
Existing studies often rely on complex setups that run full media stacks, including encoders, virtual camera devices, injected video with QR codes, and screen capture~\cite{macmillan:perf-video-conferencing, chang:can-you-see-me, yi:domino, fries:stars, varvello:vca-performance-in-wild}.
These setups provide detailed and accurate insight into RTC behavior, but they are hard to scale to large, unattended, long-running measurement campaigns.
Even on cloud servers, where headless browsers and custom WebRTC binaries can be installed, these setups are costly to deploy and maintain.
More critically, they are hard to adapt to constrained devices, such as the probes of public measurement testbeds, which typically lack the CPU, memory, and programmability to run a browser or a full media stack.
As a result, RTC measurement studies in prior work tend to be limited to lab settings~\cite{chang:can-you-see-me,yi:athena,yi:domino} or a handful of well-resourced vantage points~\cite{varvello:vca-performance-in-wild,baltaci:real-time-video-cell}.

We argue that measuring RTC performance at scale, and possibly that of other applications, can be simplified with a lightweight mechanism that measures what matters without running a full application.
Such a custom setup has several advantages.
First, running only the essential logic keeps the system lightweight.
RTC Speed Test uses at most about 1.5\% of a CPU core on a Raspberry Pi 5, follows configurable traffic patterns, and can be configured to stay within the quotas that apply to public measurement infrastructure, particularly residential nodes.
In contrast, a full WebRTC application uses one to two full cores on a standard desktop machine.
Second, full control over packet formats enables optimizations such as carrying frame identifiers and frame types in packet headers throughout the experiment toolchain, avoiding workarounds such as QR codes embedded in video frames.
Third, a custom system also makes deployment in lightweight containers possible.
Packaging a full WebRTC stack with minimal container privileges is challenging, because it requires access to camera and microphone devices, even if they are virtual, and it has many dependencies.
Taken together, RTC Speed Test significantly simplifies experiment setups: it reproduces GCC's behavior with synthetic traffic and estimates QoE from packet-level observations without a full media stack, so it is designed to run unattended on constrained probes at scale.

\section{RTC Speed Test}
\label{sec:speed-test}

The objective of RTC Speed Test is to provide a lightweight tool that accurately estimates video-conferencing performance without the overhead of existing measurement setups and full application stacks.
The core challenge is to dissect the components of a video-conferencing application and decide exactly which ones are required.
We use libwebrtc~\cite{libwebrtc} as a reference and analyze its behavior carefully.
For the required components (e.g., media packetization, rate control, feedback reports, jitter buffer), we implement the same logic as in WebRTC in a new C++ application.

We now describe RTC Speed Test, outlining the system design~(\S\ref{sec:design}), explaining how we bridge network-layer measurements to QoE-related metrics~(\S\ref{sec:qoe}), before validating its behavior against WebRTC inside Chromium~(\S\ref{sec:faithfulness}).

\begin{figure*}[t]
    \centering
    \includegraphics[width=\textwidth]{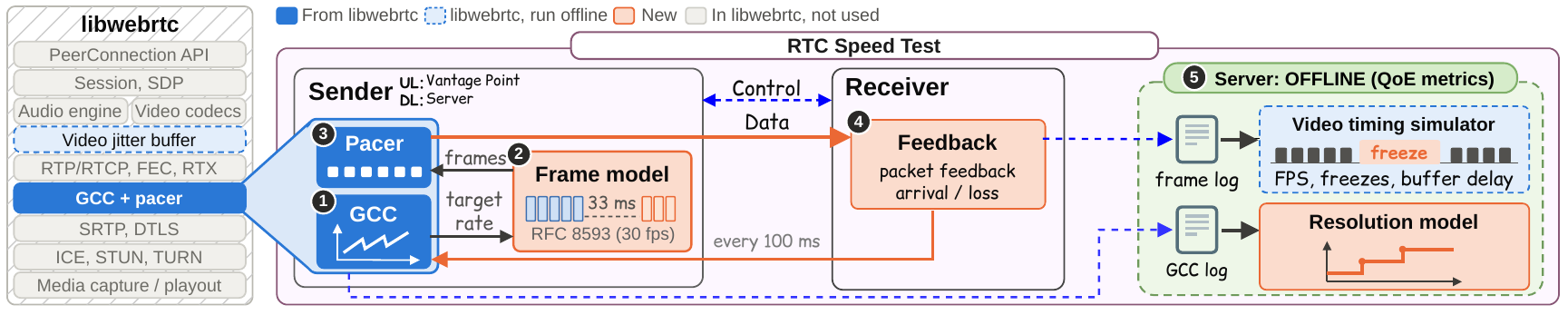}
    \vspace{-4mm}
    \caption{System Overview}
    \label{fig:arch}
    \vspace{-2mm}
\end{figure*}

\subsection{System Design}
\label{sec:design}

Although libwebrtc provides a blueprint, it is far from a distributed measurement system that enables speed-test-like functionality or large-scale measurement.
We therefore identify the relevant components of libwebrtc and implement their logic in a new, lightweight system that can be deployed on distributed nodes and servers.
Most importantly, these include GCC at the sender and the jitter-buffer logic at the receiver.
Perhaps surprisingly, GCC accounts for only about 2\% of the WebRTC codebase and the jitter buffer for 0.5\%~\cite{webrtc-src}.

The full system architecture is depicted in Figure~\ref{fig:arch}.
RTC Speed Test runs between a client on a vantage point (VP) (e.g., Ark node) and a server in the cloud.
It supports both uplink and downlink measurements, but each session is unidirectional and initiated by the client.
The client sends video-like traffic in an uplink measurement, while the server sends it in a downlink measurement.
The sender runs the congestion controller~\ding{182}, traffic generator (including the frame model)~\ding{183}, and pacer~\ding{184}.
The receiver timestamps arriving packets and returns feedback~\ding{185}.
In a second, offline step, the server replays the session logs offline to estimate QoE metrics~\ding{186}.
A TCP control connection between client and server handles session setup, RTT measurements, and carries the client's measurement logs at session end.
The measurement traffic and packet feedback are exchanged separately over UDP.

\subsubsection{Connection Establishment and Session Setup}

Residential, campus, and wireless vantage points are often behind NATs.
In RTC Speed Test, for uplink measurements, outgoing UDP packets open a NAT mapping through which feedback packets return.
For downlink measurements, the client sends a UDP discovery packet, and the server replies with the client's observed public address and port, which the client includes in its TCP session request.
The server then sends measurement traffic to this endpoint, while the client's outgoing feedback reports keep the NAT mapping active.
If the mapping changes, the server updates the destination to the source address and port of the latest feedback packet, which carries the session ID.
This mechanism is a simplified, lightweight form of ICE's reflexive address discovery~\cite{ice-rfc, stun-rfc}.

\vspace{7mm}
\subsubsection{Congestion Control and Traffic Generation}
\label{sec:gcc-traffic-generation}
\par\vspace{0.75em}\noindent\hspace{0pt}

\parahead{Computing Target Rate}
The congestion controller computes a target bit rate for the video stream, and its pushback controller lowers that rate further when too much data is in flight~(\S\ref{sec:background}).
It does not currently send audio packets; we leave audio to future work and discuss the implications of this in Section~\ref{sec:discussion}.
Each session starts at WebRTC's default initial bitrate of 300\,kbps.
We cap the maximum send rate at 4 Mbps (about twice what popular video-conferencing applications use~\cite{macmillan:perf-video-conferencing}) to keep the network load at our vantage points low.

\parahead{Traffic Generation}
As RTC Speed Test has no real video encoder, we use a synthetic frame model to generate frames at the target bitrate.
It uses the statistical codec model of RFC~8593~\cite{rfc8593}, implemented in Cisco's syncodecs~\cite{syncodecs}.
RTC Speed Test's target frame rate is set to 30 frames per second, which is typical in video conferencing~\cite{michel:passive-measurement-zoom}.
We generate network packets that resemble frames with random variation in frame sizes and intervals.
Real encoders react to a new target rate with a delay, and their frame sizes fluctuate briefly, often it starts with a large intra-coded frame~\cite{rfc8593}.
To mimic this, when the target rate changes by more than 10\% (the example threshold in the RFC), the model produces a burst of frames and ignores further rate changes for 100\,ms (the syncodecs default).
When the pushback controller reduces the encoder rate, the sender drops frames and lowers the rate given to the model, as in WebRTC.
The generated frames are passed to our implementation of the pacer logic, which splits them into packets up to WebRTC's video packet size limit and queues them for transmission.
The pacer uses a leaky bucket to drain the queue at 1.1 times GCC's target rate~\cite{webrtc-src}.

\parahead{Active Probing}
We also adopt GCC's active probing logic, which sends short bursts of packets above the current rate to find the available bandwidth, at startup and after significant rate drops.
Because GCC's additive increase is slow, probing lets it find available bandwidth quickly when the rate is low, instead of waiting for many feedback cycles.
Our implementation uses only padding packets.
WebRTC additionally uses queued video packets.
Probing is capped at 4\,Mbps.

\subsubsection{Feedback Report and Recovery}
\par\vspace{0.75em}\noindent\hspace{0pt}
\label{sec:feedback}

\parahead{Packet Feedback}
In WebRTC, GCC receives per-packet arrival times through periodic RTCP transport-wide congestion control (TWCC) feedback, which is the key input to the controller.
We do not use RTCP; instead, we implement a simplified feedback protocol over UDP that also provides arrival and loss information.
The receiver timestamps every packet, and each report lists sequence numbers with arrival times, marking missing packets as lost.
Packets that arrive after a report is sent appear in the next report.
WebRTC adapts its feedback interval between 50 and 250\,ms so that feedback uses about 5\% of the receiver's estimated outgoing bandwidth, which clamps it to 50\,ms at video-call rates~\cite{webrtc-src}.
We send video in one direction only, so the receiver has no such estimate.
Instead, we set the interval to a configurable 100\,ms, which on average detects congestion about 25\,ms later than WebRTC, a known cost of slower feedback~\cite{rfc8888}.

\parahead{Retransmissions}
In addition to sending feedback to GCC, the receiver uses WebRTC's negative acknowledgments (NACK) to request retransmissions~\cite{webrtc-src}.
When it detects a gap in the sequence numbers, the receiver sends a NACK once per RTT until the packet arrives.
WebRTC learns the RTT from RTCP receiver reports, whereas RTC Speed Test sends its own RTT probe once per second over the TCP control channel.
The sender retransmits each requested packet from its send history, queuing it ahead of new video in the pacer.
RTC Speed Test does not implement forward error correction (FEC), so retransmission is the only repair mechanism.
We discuss this limitation further in Section~\ref{sec:discussion}.

\subsection{QoE from Network-Level Artifacts}
\label{sec:qoe}

We now explain how QoE metrics such as frame rate, jitter-buffer delay, freezes, and bitrate can be estimated from transport-layer artifacts, such as loss, jitter, and arrival times, as long as the end-to-end pipeline is close enough to the real application.

\subsubsection{Frame Rate, Jitter-Buffer Delay, and Freezes}

The jitter-buffer delay depends on network jitter and balances end-to-end delay against freezes (\S\ref{sec:background}).
Simulating playback timing and freezes therefore requires jitter-buffer logic that adapts to the measured network conditions.
Our receiver has no decoder, so we replay each session offline on our VM server through libwebrtc's video timing simulator (Chromium~155)~\cite{webrtc-src}.
During a session, RTC Speed Test logs the arrival time or loss of every packet, including retransmissions, and which packets form each frame.
The simulator reads only RtcEventLog files, Chrome's format for logging WebRTC events, so we convert our logs into a receive-side RtcEventLog.
The simulator then runs libwebrtc's own receive code, including its jitter buffer, on these packets.

For each frame, the simulator reports the jitter-buffer delay, the target delay, and when the frame leaves the jitter buffer for decoding.
We count frames per second to obtain the frame rate, and measure gaps between consecutive frames to obtain freeze count and duration.
As in libwebrtc~\cite{webrtc-src}, a freeze occurs when a gap is at least three times the average inter-frame gap over the last 30 frames and exceeds that average by at least 150\,ms.
Although the frames are synthetic, we simulate the inter-frame dependencies of a conferencing codec (typically a chain of P frames), so a late frame can delay later frames that arrived on time.
Section~\ref{sec:faithfulness} compares these estimates with Chromium's statistics.

\subsubsection{Bit Rate and Video Resolution}

\begin{figure}[t]
    \centering
    \includegraphics[width=0.95\linewidth]{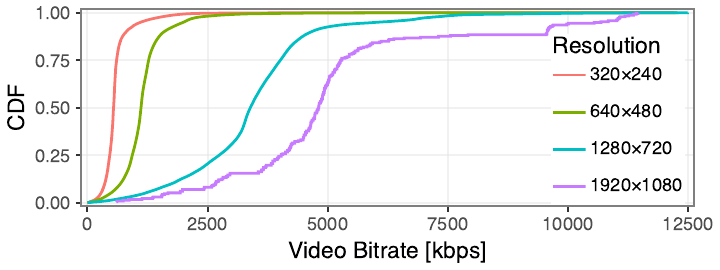}
    \vspace{-3mm}
    \caption{Zoom video bitrates per resolution on campus.}
    \label{fig:zoom-resolution-cdf}
    \vspace{-3mm}
\end{figure}

\begin{table}[t]
    \small
    \centering
    \caption{Cross-validation of resolution prediction.}
    \label{tab:zoom-resolution-model}
    \begin{tabular}{c c c c c}
        \toprule
        \makecell{Window\\Length} & Accuracy & \makecell{Recall\\320$\times$240} & \makecell{Recall\\640$\times$480} & \makecell{Recall\\1280$\times$720+} \\
        \midrule
        1 & 0.870 & 0.867 & 0.880 & 0.751 \\
        2 & 0.896 & 0.892 & 0.906 & 0.783 \\
        4 & 0.924 & 0.936 & 0.923 & 0.827 \\
        8 & 0.933 & 0.952 & 0.926 & 0.842 \\
        \bottomrule
    \end{tabular}
    \vspace{-2mm}
\end{table}

Resolution is a core video quality metric, but without an encoder we cannot observe it directly.
It depends on the target bitrate, though codecs and encoder settings can yield different resolutions for the same bitrate.
To estimate the resolution a user can expect, we model the relationship between target bitrate and resolution in a popular production application, Zoom.

We used Zoom API data obtained in cooperation with our campus IT department via Zoom's Quality of Service API~\cite{zoom-api} (details in Appendix~\ref{apx:zoom-api}).
The data set spans 9,228 meetings from February 1--28, 2023, with 2,959,874 samples of per-participant video and audio quality metrics from 17,625 unique participants.

Zoom mainly uses four resolutions: 320$\times$240, 640$\times$480, 1280$\times$720, and 1920$\times$1080.
We filtered out uncommon intermediate resolutions and swapped width and height for participants in portrait mode.
We only considered outgoing video streams, since the fine-grained target bitrate is often available only for these; incoming streams may be subject to additional rate control by a selective forwarding unit (SFU)~\cite{michel:passive-measurement-zoom, michel:scallop}.
After filtering, 1,834,273 samples remain: 683,513 at 320$\times$240, 1,068,342 at 640$\times$480, 71,185 at 1280$\times$720, and 233 at 1920$\times$1080.
Because 1080p has too few samples, we merged it with 720p.
Figure~\ref{fig:zoom-resolution-cdf} shows the distribution of video bitrates for each resolution class.

We trained a model that predicts the expected resolution from target bitrate.
From each video stream, we took windows of 1, 2, 4, and 8 consecutive bitrate readings, labeled with their resolution class and described by summary statistics of the frame-rate-normalized bitrate (mean, median, standard deviation, minimum, maximum, last value, and slope).
A decision tree with at most 8 leaves on the window median alone performed comparably to using all features, so we used it for simplicity.

We evaluated with five-fold cross-validation, stratified by class and grouped by user so that no user appears in both training and test sets.
Table~\ref{tab:zoom-resolution-model} reports accuracy and per-class recall for each window size.
Accuracy rose from 0.870 at window size 1 to 0.933 at size 8.
Recall at 320$\times$240 and 640$\times$480 also improved with window size, while recall at 1280$\times$720 and above stayed lower, likely due to fewer samples and bitrate overlap with 640$\times$480 (Figure~\ref{fig:zoom-resolution-cdf}).
The model is specific to Zoom and may not generalize, but it suffices for estimating expected resolution from target bitrate.
We apply it to the GCC target rate, which RTC Speed Test logs with every feedback report, using window size 8 over 5\,s bins of mean rate and sliding by one reading, so estimates update every 5\,s.
This yields 22 estimates per session, from 30\,s after the start to 5\,s before the end.

\subsection{Faithfulness}
\label{sec:faithfulness}

RTC Speed Test generally uses the same logic as libwebrtc, but its surrounding components differ, which can lead to different GCC decisions under the same network conditions, since GCC adjusts its rate based on packet timing and feedback.
We validate that RTC Speed Test reproduces WebRTC's GCC rate-control behavior in two steps.
First, we replay the same feedback traces through both our GCC implementation and libwebrtc's controller and check that they make the same decisions (\S\ref{sssec:cc-validation}).
Second, we run RTC Speed Test and Chromium video calls under the same network conditions, each generating its own traffic and feedback, and compare their GCC behavior and QoE metrics (\S\ref{sssec:e2e-validation}).

\subsubsection{Congestion Controller Validation}
\label{sssec:cc-validation}

\begin{figure}[t]
    \centering
    \includegraphics[width=0.9\columnwidth]{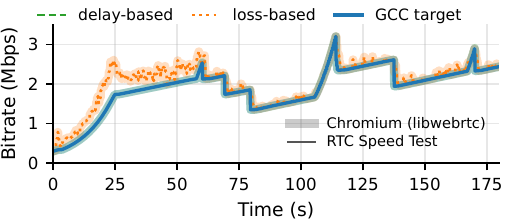}
    \vspace{-3mm}
    \caption{Chromium's (thick line) and RTC Speed Test's (thin line) rate estimation for one test. The delay-based estimate overlaps the GCC target rate.}
    \label{fig:gccVSport}
\end{figure}

We validate RTC Speed Test's congestion controller by replaying feedback traces in two ways.
First, we run 40 WebRTC video calls of 180\,s each using headless Chromium, over a loopback interface shaped with netem that varied link capacity, delay, jitter, and loss.
We use Chromium's fake capture to play a 720p, 60\,fps video, and record the 115,937 feedback reports and GCC outputs.
We then replay the feedback reports through our GCC implementation and compare its rate estimates, congestion window, and detector states with libwebrtc's GCC outputs after each report.
The outputs match across all 40 tests and Figure~\ref{fig:gccVSport} shows the results for one such test as an example.
Second, we repeat the comparison using feedback collected by RTC Speed Test in our large-scale deployment.
We wrap libwebrtc's GCC implementation in a small harness built inside the Chromium codebase, which reads a feedback trace and passes each report to the controller.
We feed the harness traces from 129 sessions spanning all access types and the range of good to poor network conditions.
We compare its outputs with RTC Speed Test's on every trace, and all outputs are identical after every feedback report.

\subsubsection{End-to-End Validation}
\label{sssec:e2e-validation}

With the congestion controller validated, we close the loop by running the complete RTC Speed Test pipeline (1--5) shown in Figure~\ref{fig:arch}.
The offline replay confirms that our GCC implementation makes the same decisions as libwebrtc, but does not tell us whether the complete system behaves like a real video call.
To test this, we compare RTC Speed Test with video-only Chromium~v155 calls over the same emulated path to see how closely their GCC behavior and QoE metrics match.

We reconstructed five network paths from our own deployment sessions (Table~\ref{tab:netem-paths} in Appendix~\ref{app:vali_extra}) using Linux NetEm, updating capacity, delay, jitter, and loss every second.
Chromium played the Foreman~\cite{foreman} test sequence (352$\times$288, 30\,fps) through fake capture and encoded it with VP8, with FEC disabled to match RTC Speed Test.
We chose 5 representative network paths, and labeled them accordingly: Cellular 1/2, Starlink, Cable, and Fiber.
We ran 20 calls of 180\,s per tool on each path, 200 calls in total.
We discarded the first 30\,s to avoid startup effects.

\begin{table*}[t]
    \small
    \centering
    \setlength{\tabcolsep}{3pt}
    \caption{RMSE of GCC behavior and QoE metrics across five emulated network paths}
    \vspace{-3mm}
    \label{tab:validation-rmse}
    \begin{tabular*}{\textwidth}{@{\extracolsep{\fill}}lccccc@{}}
\toprule
Metric & Cellular 1 & Cellular 2 & Starlink & Cable & Fiber \\
\midrule
GCC target~(Mbps) & \textbf{0.13} (0.16/0.12) & \textbf{0.21} (0.13/0.20) & \textbf{0.36} (0.32/0.36) & \textbf{0.37} (0.25/0.30) & \textbf{0.26} (0.25/0.23) \\
Rate reduction~(\% points) & \textbf{10.09} (5.42/7.42) & \textbf{5.93} (5.13/4.93) & \textbf{13.01} (5.06/13.20) & \textbf{8.36} (4.79/9.19) & \textbf{5.04} (5.51/3.29) \\
Reaction time~(s) & \textbf{0.18} (0.19/0.18) & \textbf{0.40} (0.17/0.37) & \textbf{0.25} (0.23/0.22) & \textbf{0.47} (0.15/0.62) & \textbf{0.32} (0.23/0.36) \\
\midrule
Jitter-buffer target~(ms) & \textbf{14.54} (5.92/12.79) & \textbf{26.74} (11.62/19.12) & \textbf{42.60} (44.86/33.12) & \textbf{26.98} (7.33/11.68) & \textbf{25.20} (4.34/13.92) \\
Jitter-buffer delay~(ms) & \textbf{23.52} (9.87/19.83) & \textbf{29.99} (13.94/24.55) & \textbf{95.24} (93.66/90.93) & \textbf{42.74} (26.18/37.36) & \textbf{29.24} (6.52/21.65) \\
Frame rate~(fps) & \textbf{1.76} (0.63/1.42) & \textbf{2.30} (1.11/1.54) & \textbf{3.81} (2.79/3.01) & \textbf{2.32} (1.58/1.96) & \textbf{1.98} (0.77/1.59) \\
\midrule
Freezes per call (count) & \textbf{0.00} (0.00/0.00) & \textbf{0.18} (0.10/0.27) & \textbf{1.24} (1.33/1.31) & \textbf{2.31} (2.16/2.38) & \textbf{0.00} (0.00/0.00) \\
Freeze duration~(s) & \textbf{0.00} (0.00/0.00) & \textbf{0.05} (0.02/0.07) & \textbf{0.61} (0.49/0.63) & \textbf{0.77} (0.60/0.79) & \textbf{0.00} (0.00/0.00) \\
\bottomrule
    \end{tabular*}
    \vspace{2pt}
    \parbox{\textwidth}{
        \footnotesize Each cell: \textbf{R-C} (C-C / R-R).
    }
    \vspace{-5mm}
\end{table*}

\begin{figure}[t]
    \centering
    \includegraphics[width=\columnwidth]{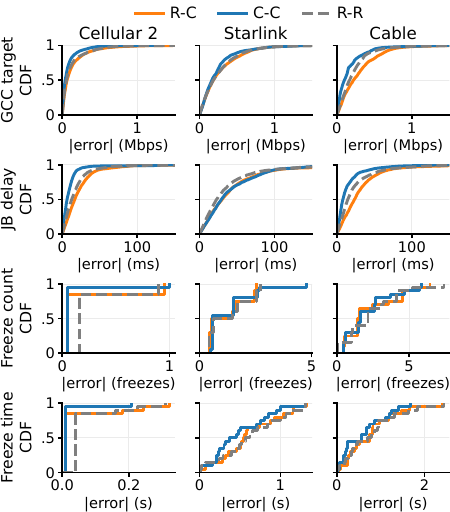}
    \caption{CDFs of absolute errors on Cellular~2, Starlink, and Cable.
    R: RTC Speed Test; C: Chromium.}
    \label{fig:validation-errors}
    \vspace{-4mm}
\end{figure}

Even under the same network conditions, Chromium calls can differ because the encoder produces frames with varying sizes and timing.
RTC Speed Test also introduces variation through its synthetic frame model.
To account for these, we compare: (i) RTC Speed Test vs.\ Chromium (R-C), (ii) Chromium vs.\ Chromium (C-C), and (iii) RTC Speed Test vs.\ RTC Speed Test (R-R).
C-C provides a baseline for Chromium's run-to-run variation, while R-R measures variation within RTC Speed Test.
We report absolute-error CDFs and Root Mean Square Error (RMSE) for GCC behavior and QoE metrics.

For R-C, we compare each RTC Speed Test run with the mean GCC target rate of the 20 Chromium calls at each 50 ms timestamp, both aligned from the start of the analyzed window.
For C-C and R-R, each run is compared with the mean of the other 19 runs from the same system.
We use the same approach for jitter-buffer metrics at 1\,s intervals, while freeze count and duration are compared per call.

Table~\ref{tab:validation-rmse} shows that R-C target-rate errors are close to the C-C baseline on Cellular 1, Starlink, and Fiber, with RMSEs of 0.26 vs.\ 0.25\,Mbps on Fiber, but higher on Cellular 2 and Cable (0.37 vs.\ 0.25\,Mbps on Cable).
Figure~\ref{fig:validation-errors} shows the error distributions for Cellular 2, Starlink, and Cable.

Jitter-buffer delay errors are larger than C-C on all paths except Starlink, especially on Fiber, where the RMSE is 29.2\,ms for R-C compared with 6.5\,ms for C-C.
However, R-R is also high on Fiber (21.7\,ms), which suggests that variation between RTC Speed Test runs contributes to the R-C error.
Freeze-count errors are close to C-C on Starlink and Cable, while freeze-duration errors are higher (Figure~\ref{fig:validation-errors}).
Table~\ref{tab:validation-rmse} also reports errors for GCC rate reduction and reaction time, jitter-buffer target delay, and frame rate.

One possible source of the larger jitter-buffer errors is our synthetic frame model (\S\ref{sec:gcc-traffic-generation}).
We explored whether adjusting the frame model and pacing parameters could reduce these errors (Appendix~\ref{app:vali_extra}).

Overall, the end-to-end validation shows that RTC Speed Test and Chromium behave similarly under the same network conditions, despite differences in how they generate video traffic.
The similarity is higher for GCC behavior, while video-quality metrics show more variation across runs.

\section{RTC Speed Test in Action}
\label{sec:in-action}

We now show how RTC Speed Test works in practice. We first describe its deployment and then show how each test traces the cross-layer chain from network delay spikes to GCC's rate decisions and, ultimately, video quality.

\subsection{Deployment}
\label{ssec:deployment}

We deployed RTC Speed Test on 55 residential vantage points: 49 CAIDA Ark nodes in 20 countries, four LEOScope Starlink terminals, and two additional 5G nodes.
The Ark nodes are in North America (24), Europe (17), Oceania (5), Asia (2), and South America (1); overall, the deployment includes 46 wired broadband, 4 cellular (LTE/5G), and 5 Starlink nodes.
Each vantage point runs one 180\,s session per hour, alternating between up- and downlink.
To explore whether shorter tests might miss degradations, Appendix~\ref{apx:test-duration} shows when the first video freeze or large GCC rate reduction occurs.

The client is a 2\,MB C++ binary in a 10\,MB Alpine-based container image for amd64, arm64, and arm/v7.
On a Raspberry Pi 5 (4\,GB), it uses about 1.5\% of a CPU core when sending (uplink) and 0.4\% when receiving (downlink), showing its low resource use.
Our servers run on four Google Compute Engine VMs, one per region: Oregon (us-west1), Northern Virginia (us-east4), Frankfurt (europe-west3), and Singapore (asia-southeast1).
Each is a c4a-standard-1 instance (one Arm-based Google Axion vCPU, 4\,GB memory) running Ubuntu 24.04 with a static public IP.
The server runs in a 6\,MB (21\,MB on disk) Alpine-based container.
Each vantage point uses its geographically nearest server.

\subsection{Cross-Layer RTC Diagnostics}
\label{ssec:cross-layer}

\begin{figure}[t]
    \centering
    \includegraphics{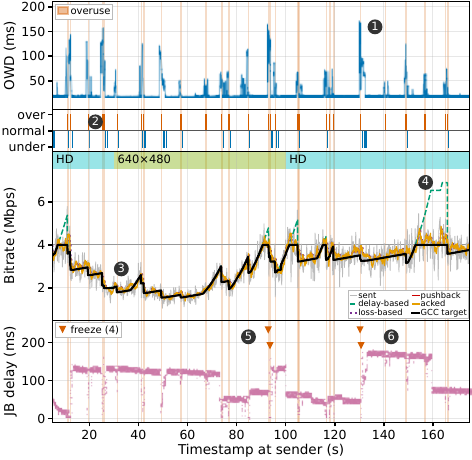}
    \vspace{-3mm}
    \caption{Downlink session to Ark node on a cable link.}
    \label{fig:one_run}
    \vspace{-6mm}
\end{figure}

To show how RTC Speed Test connects network conditions to GCC's decisions and estimated video quality, we show a subset of the metrics it reports.
Together they give a cross-layer view, from network artifacts (e.g., latency) to internal application state and resulting quality.
Figure~\ref{fig:one_run} shows one such view for a single downlink session between an Ark node on a cable link in San Diego, CA and a server in Oregon.

On the network side, we see frequent short delay spikes up to 170\,ms with at a base delay of about 20\,ms~\ding{182}.

Inside the application, these spikes trigger two responses: GCC reduces its rate, and the receiver's jitter buffer increases its delay to absorb them.
GCC's delay detector enters the overuse state~\ding{183} based on the rising delay trend and cuts the target to about 85\% of the acknowledged bitrate.
As the queue drains, the detector briefly reports underuse, and GCC holds its rate during this period.
Once the detector returns to the normal state, GCC increases the target again.
Another spike a few seconds later triggers a second cut~\ding{184}.
As the target recovers to the cap of 4 Mbps, the delay-based estimate grows by about 8\% per second~\ding{185}.
GCC bounds the estimate to 1.5 times the acknowledged bitrate.

Finally, the spikes also affect video quality.
The estimated resolution drops from HD to 640$\times$480 at about 30\,s and returns to HD at about 100\,s, once GCC recovers.
The video freezes four times, twice at about 93\,s and twice at about 130\,s, for 0.9\,s in total, which coincide with the two highest one-way delay spikes~\ding{186}.
The jitter buffer raises its delay to about 170\,ms in response, and it takes almost 30 seconds to bring it back down~\ding{187}.

\begin{table}[t]
    \small
    \centering
    \caption{RTC Speed Test tests per access type and direction, 2026-10-01 to 2026-11-09, after exclusions.}
    \label{tab:calls-access-type}
    \begin{tabular}{l c r r r r}
        \toprule
        \makecell{Access\\Type} & Nodes & Uplink & Downlink & \makecell{Total\\Tests} & \makecell{Total\\Hours} \\
        \midrule
        Fiber & 32 & 14,592 & 14,525 & 29,117 & 1,456   \\
        Cable & 5 & 2,298 & 2,291 & 4,589 & 229   \\
        Cellular & 4 & 1,379 & 1,063 & 2,442 & 122 \\
        Starlink & 5 & 1,614 & 1,315 & 2,929 & 146 \\
        Undetermined & 9 & 3,444 & 3,472 & 6,916 & 346 \\
        \midrule
        Total & 55 & 23,327 & 22,666 & 45,993 & 2,300 \\
        \bottomrule
    \end{tabular}
    \vspace{-5mm}
\end{table}
\begin{figure}[t]
    \centering
    \includegraphics[width=\columnwidth]{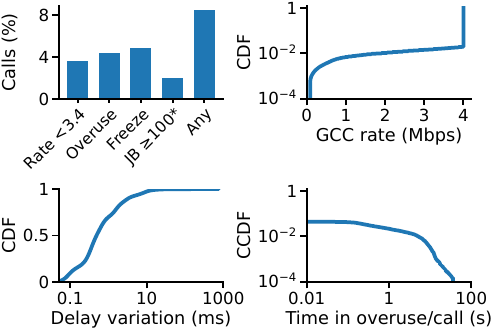}
    \caption{Quality degradations and GCC behavior across the entire dataset.}
    \label{fig:q1_degradation}
\end{figure}

\begin{figure}[t]
    \centering
    \includegraphics[width=0.90\linewidth]{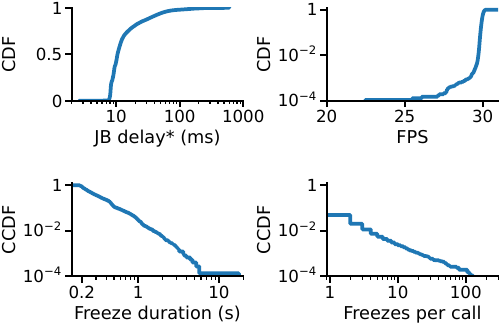}
    \caption{Video QoE metrics across the entire dataset.}
    \label{fig:q1_video}
    \vspace{-4mm}
\end{figure}

\begin{figure}[t]
    \centering
    \includegraphics[width=\columnwidth]{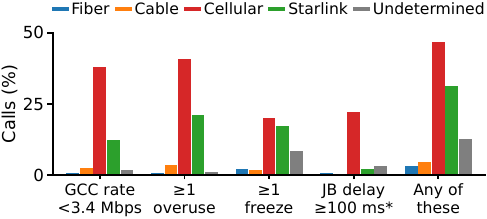}
    \caption{Share of calls with degradations by access type.}
    \label{fig:q2_degradation}
    \vspace{-4mm}
\end{figure}

\begin{figure}[t]
    \centering
    \includegraphics[width=\columnwidth]{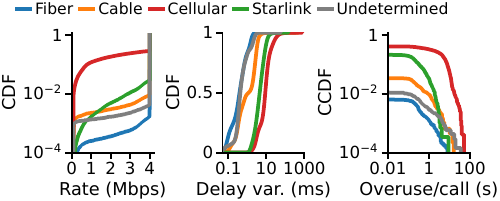}
    \caption{GCC by access type:
    target rate and delay variation per second, and time in
    overuse per call.}
    \label{fig:q2_gcc}
    \vspace{-4mm}
\end{figure}

\begin{figure*}[t]
    \centering
    \begin{subfigure}[t]{0.725\textwidth}
        \vspace{0pt}
        \centering
        \includegraphics[scale=0.95]{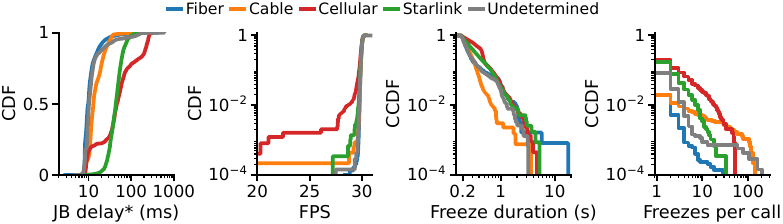}
        \caption{Video QoE.}
        \label{fig:q2_video}
    \end{subfigure}
    \hfill
    \begin{subfigure}[t]{0.245\textwidth}
        \vspace{0pt}
        \centering
        \includegraphics[scale=0.95]{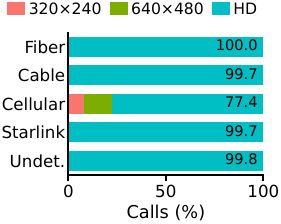}
        \caption{Predicted resolution.}
        \label{fig:q2_resolution}
    \end{subfigure}
    \vspace{-2mm}
    \caption{Video by access type.
        (a) Video QoE: mean jitter-buffer delay and frame rate per call, freeze duration, and freezes per call.
        (b) Predicted resolution per call. The number is the HD share (\%). Undet.: undetermined.}
    \label{fig:q2_video_res}
    \vspace{-1mm}
\end{figure*}

\begin{figure}[t]
    \centering
    \includegraphics[width=0.9\columnwidth]{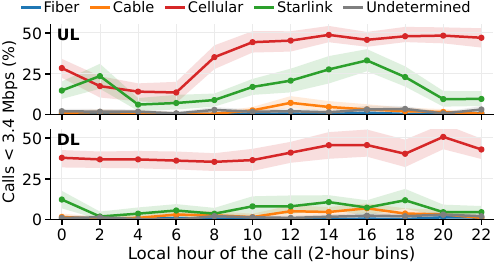}
    \vspace{-3mm}
    \caption{Share of tests with target rate below 3.4\,Mbps by local time. The bands show 95\% confidence intervals.}
    \label{fig:diurnal}
    \vspace{-1mm}
\end{figure}
\begin{figure}[t]
    \centering
    \includegraphics[width=0.9\columnwidth]{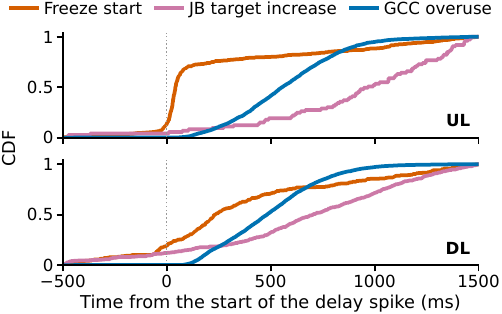}
    \caption{Cellular: timing of freezes, jitter-buffer target increases, and GCC overuse after delay spikes, for events where each occurs.}
    \label{fig:cell_timing}
    \vspace{-3mm}
\end{figure}

\begin{figure}[t]
    \centering
    \includegraphics[width=\columnwidth]{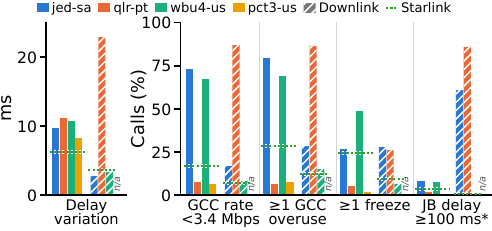}
    \caption{Median delay variation and share of calls with each sign of degradation per cellular node and direction (solid: uplink; striped: downlink). Dotted lines show all Starlink calls as a reference.}
    \label{fig:cell_nodes}
    \vspace{-3mm}
\end{figure}

\begin{figure*}[t]
    \centering
    \begin{subfigure}[t]{0.4\textwidth}
        \centering
        \includegraphics[width=\linewidth]{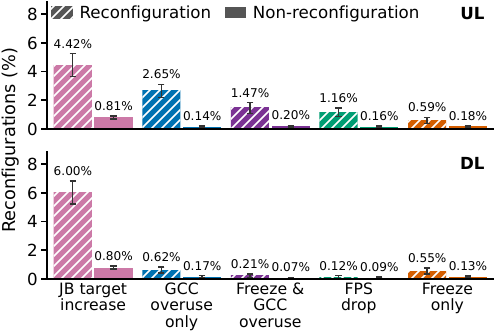}
        \vspace{-4.5mm}
        \caption{Freezes and overuse due to reconfigurations.}
        \label{fig:starlink_split}
    \end{subfigure}
    \hspace{1cm}
    \begin{subfigure}[t]{0.4\textwidth}
        \centering
        \includegraphics[width=\linewidth]{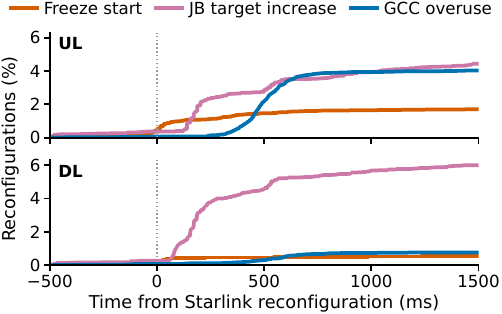}
        \caption{Timing of freezes, JB increases, and overuse.}
        \label{fig:starlink_timing}
    \end{subfigure}
    \vspace{-4mm}
    \caption{Impact of Starlink reconfigurations: most have neither freezes nor GCC overuse, but both are more common near reconfigurations, with freezes typically occurring first.}
    \label{fig:starlink_reconfig}
\end{figure*}

\begin{figure}[t]
    \centering
    \includegraphics{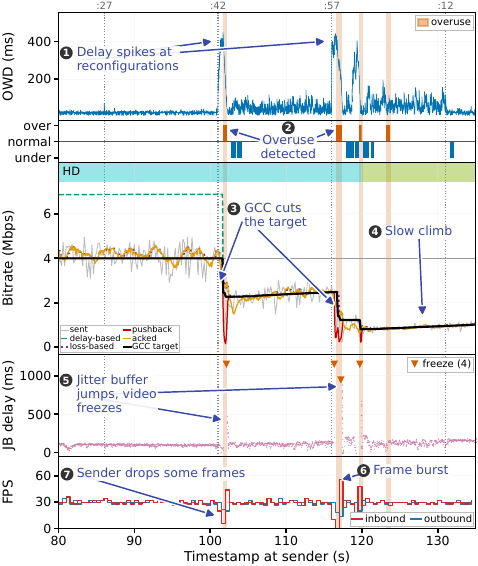}
    \vspace{-3mm}
    \caption{One uplink session over Starlink (Delft, NL):
    two reconfigurations at :42 and :57 increase delay,
        trigger GCC rate reductions, and cause video stalls.}
    \label{fig:starlink_example}
    \vspace{-5mm}
\end{figure}

\section{Measurement Study}
\label{sec:measurement}

To illustrate the range of measurements possible with RTC Speed Test, we use it to characterize the frequency and severity of RTC performance degradations at scale under real-world access-network conditions.
The dataset is summarized in Table~\ref{tab:calls-access-type}.
We collected 46,481 sessions from 55 nodes in 20 countries between Oct.~1 and Nov.~9, 2026.
We exclude 488 sessions (1\%) affected by errors, such as clock jumps or truncated sessions.
The remaining 45,993 sessions total about 2,300 hours, split almost evenly between up- and downlink.

\subsection{RTC Performance Degradation}
\label{sec:overall}

We first ask how often RTC quality suffers across the entire dataset, and what the characteristics of those degradations are.
Most sessions perform well, especially over wired links, yet we observe a long tail of often substantial quality degradations (e.g., rate reductions and video freezes).
Overall, 8.4\% of calls show at least one of four signs of degradation (Figure~\ref{fig:q1_degradation}):

\begin{enumerate}[label=(\roman*), leftmargin=2.5em, itemsep=0pt, topsep=0.25em]
    \item The GCC target rate falls below 3.4\,Mbps for at least one second in 3.6\% of sessions.
    \item GCC detects overuse at least once in 4.4\% of sessions.
    \item Video freezes at least once in 4.9\% of sessions.
    \item Mean jitter-buffer delay is at least 100\,ms in 2.0\% of sessions.\footnote{We report jitter-buffer delay only for the 30,239 calls before *October 27, as a change to the pacing factor on that date shifted its distribution.}
\end{enumerate}

\noindent
For (i), a single overuse response from our 4\,Mbps cap lowers the target to about 85\% of the acknowledged bitrate, or about 3.4\,Mbps (\S\ref{sec:in-action}); the threshold therefore captures significant reductions beyond one brief backoff, and does not count calls whose target stays between 3.4\,Mbps and the cap.
For (iv), we use 100\,ms because it is more than twice the median delay of any access type in our measurements (10--46\,ms) and accounts for two-thirds of the 150\,ms one-way delay guideline~\cite{itu:g114}.
Measured per call second, GCC's target rate remains at the cap 98.0\% of the time and falls below 3.4\,Mbps only 1.6\% of the time (Figure~\ref{fig:q1_degradation}, left).
Looking at the network itself, we measure delay variation as the absolute difference between the arrival and sending gaps of consecutive packet groups, averaged over each second (\S\ref{sec:background}).
Across all call seconds, the median delay variation is 0.5\,ms, but it reaches 15.6\,ms at the 99th percentile (Figure~\ref{fig:q1_degradation}, middle), showing that short delay spikes are rare but not negligible.

Taken together, RTC performance is good for the majority of sessions where GCC stays at the cap almost all the time, and playback is smooth, with a median per-call mean jitter-buffer delay of 10.5\,ms.
Yet, degradations are not negligible.
A small but persistent tail of sessions experiences rate reductions, repeated freezes, and elevated buffering (Figure~\ref{fig:q1_video}).

\subsection{RTC Across Access Technology}
\label{access-type}

Another strength of our deployment is the diversity of access-network technologies (e.g., cellular vs. cable), which allows us to compare RTC performance across them.

\parahead{Inferring Access Technology}
While every vantage point is in a residential network, we do not always know its access technology, so we need to infer it for the remaining nodes.
For all nodes except the Starlink, cellular, and owner-confirmed ones, we use Scamper~\cite{luckie:active-mux} to measure the round-trip delay to the first router of the node's ISP.
This delay is typically lowest on fiber, higher on cable, and highest on DSL~\cite{bajpai:last-mile}.
We label a node fiber if this minimum delay is about 2\,ms or less, with low variance across samples.
Otherwise, a node is cable or DSL: if its ISP operates a cable network and its delay shows high jitter, we label it cable, since cable links show higher jitter than DSL~\cite{dischinger:residential-broadband}.
We cross-check the result against the access technologies the ISP offers at the node's location, and treat reverse DNS names only as a hint, since many are outdated or generic.
Nodes we cannot classify, and the few we classify as DSL with low confidence, form the ``undetermined'' group (Table~\ref{tab:calls-access-type}).
This methodology is imperfect, and individual nodes may be misclassified, but the per-technology results match what one would expect.

\parahead{Performance Degradation Across All Calls}
Figure~\ref{fig:q2_degradation} shows how RTC performance varies substantially across access technologies.
Only a few calls on fiber and cable show any sign of degradation, compared with 12.7\% on undetermined fixed broadband, 31.2\% on Starlink, and 46.5\% on cellular.
To understand these differences, we examine delay variation and GCC's response (Figure~\ref{fig:q2_gcc}).
Delay variation is generally low on fiber and cable, but higher on cellular and Starlink.
GCC detects overuse more often on both cellular and Starlink, but only on cellular does the target rate stay reduced for long: it falls below 3.4\,Mbps for 25.9\% of cellular call seconds, compared with 1.5\% of Starlink call seconds.
Cellular calls also drop below HD resolution more often than calls on any other access type, which remain above 99\% HD (Figure~\ref{fig:q2_resolution}).
QoE-related metrics differ as well (Figure~\ref{fig:q2_video}).
The median per-call mean jitter-buffer delay ranges from 9.8 to 13.0\,ms on fiber and cable, compared with about 44--46\,ms on cellular and Starlink.
However, 22.1\% of cellular calls have a mean jitter-buffer delay of at least 100\,ms, versus 2.1\% on Starlink.
Roughly one in five Starlink and cellular sessions show freezes, and cellular additionally shows more sustained rate reductions and elevated buffering delay.

\parahead{Differences in Test Direction}
Measuring both directions matters for video conferencing, because every participant must send their own video upstream, and the uplink is often the weaker side of an access link.
Poor uplink performance by one participant can therefore degrade the QoE of everyone in the call, even when that participant's downlink is fine.
Our measurements confirm that RTC performance is generally better in the downlink, and the gap is largest on cellular and Starlink.
On both, GCC's target rate is consistently higher in the downlink than in the uplink (Figure~\ref{fig:q2_gcc_ud}), and uplink calls also see higher jitter-buffer delay.
The exception is cellular jitter-buffer delay, where one node performs much worse in the downlink than in the uplink and skews the aggregate (Figure~\ref{fig:q2_video_ud}).
Appendix~\ref{apx:uplink-downlink} breaks down uplink and downlink performance for all access types.

\parahead{Differences in Time of Day}
Our long-running deployment also enables measuring diurnal patterns.
We again break down results by access type and direction, measuring the share of calls whose GCC target rate falls below 3.4\,Mbps for at least one second, in two-hour bins of local time because uplink and downlink tests alternate hourly.
As Figure~\ref{fig:diurnal} shows, fiber and cable exhibit no visible diurnal pattern, whereas cellular and Starlink generally perform worse during the day and into the late evening.
In the uplink, cellular shows a clear difference between day and night, suggesting little spare uplink capacity during busy hours; Starlink shows the same pattern, but less pronounced.

Overall, access technology is a dominant factor in RTC performance.
Fiber and cable rarely exhibit substantial performance problems, whereas 46.5\% of cellular calls and 31.2\% of Starlink calls show at least one sign of quality degradation.
Cellular and LEO degrade differently: cellular shows sustained rate reductions and elevated buffering delay in many calls, whereas Starlink shows frequent overuse and freezes without lasting rate reductions, consistent with short-lived disruptions.
We examine these differences in detail next.

\subsection{RTC Performance in Cellular Networks}
\label{ssec:results:cellular}

Transient delay spikes as they are common in cellular networks can disrupt playback before GCC responds~\cite{yi:athena, yi:domino}.
RTC Speed Test also shows this at large scale.
Figure~\ref{fig:cell_timing} shows that uplink freezes start after a median of about 40\,ms, while GCC detects overuse after about half a second.
When both events occur during the same spike, the freeze starts first in about 80\% of uplink and 75\% of downlink cases.
This is not surprising, as the jitter buffer cannot prevent freezes when frames arrive too late, while GCC still needs feedback and an increasing delay trend before it can detect overuse.

The differences across cellular nodes are also substantial (Figure~\ref{fig:cell_nodes}).
Rate reductions are concentrated in a few nodes tested in one direction, and they do not predict playback problems.
For example, the qlr-pt (Portugal) downlink has the highest delay variation (above 20\,ms), and nearly 90\% of its calls experience rate reductions.
However, only about a quarter of these calls freeze, while most have elevated jitter-buffer delay.
In contrast, the wbu4-us (CO, USA) uplink has fewer rate reductions, yet nearly half of its calls freeze, while fewer than 10\% have elevated buffering delay.

Taken together, rate and receiver-side playback tell different stories.
A reduced target rate does not necessarily tell us whether video will freeze or experience higher buffering delay.
This underscores the need for a full end-to-end measurement pipeline as opposed to relying on a single metric, or even more so a pure bulk throughput rate.

\subsection{RTC Performance in Satellite Networks}
\label{ssec:results:leo}

Our earlier results show that Starlink calls experience freezes despite few sustained rate reductions.
Starlink's periodic link reconfigurations, which occur every 15 seconds~\cite{fries:stars}, can introduce short delay spikes.
We examine how these disruptions affect GCC and video playback from 0.5\,s before to 1.5\,s after each reconfiguration.
Figure~\ref{fig:starlink_split} shows the results of these experiments.

An important difference is when playback is affected relative to GCC's response.
Among the 120 uplink reconfigurations with both a freeze and GCC overuse, the freeze starts first in 91\% of cases, with the freeze starting a median of 106\,ms and overuse a median of 561\,ms after the reconfiguration (Figure~\ref{fig:starlink_timing}).
Playback can thus freeze before GCC detects overuse.
Figure~\ref{fig:starlink_example} shows one uplink session where two consecutive reconfigurations coincide with delay spikes above 400\,ms~\ding{182}.
GCC detects overuse~\ding{183} and cuts its target rate~\ding{184}, but before it recovers, the next reconfiguration causes another reduction~\ding{185}.
At this lower rate, our resolution model predicts a drop from HD to 640$\times$480.

Meanwhile, the receiver's jitter-buffer delay increases and playback freezes four times~\ding{186}.
Delayed frames arrive in a burst~\ding{187}, while pushback also causes the sender to drop frames~\ding{188}.
This illustrates how short delay spikes can interrupt video playback immediately, while repeated spikes can keep the sending rate and expected resolution reduced beyond the disturbance.

\section{Related Work}
\label{sec:related}

\parahead{Video-Conferencing Measurement Studies}
Since the seminal measurement study of Skype by Baset et al.~\cite{baset:analysis-of-skype}, and especially after 2019, video conferencing applications (VCAs) have been widely studied in many scenarios.
One line of work studies VCA behavior and quality using a wide range of measurement setups~\cite{bronzino:inferring-video-quality,chang:can-you-see-me,choi:zoom-session-quality, macmillan:perf-video-conferencing, sharma:webrtc-qoe-without-headers,varvello:vca-performance-in-wild}.
Others analyze specific applications' protocols, media formats, and CCAs~\cite{michel:passive-measurement-zoom, nistico:comparative-study-rtc}.
More recently, VCAs have been studied in cellular networks, dissecting the challenges that wireless transmission (e.g., multiplexing and physical-layer effects) poses for rate controllers.
Yi et al.~\cite{yi:domino,yi:athena} developed a root-cause analysis framework that automatically identifies the network and link-layer events behind RTC QoE degradations.
Baltaci et al.~\cite{baltaci:real-time-video-cell} streamed real-time video from a drone over LTE using GCC and SCReAM and analyzed the suitability of 5G for remote drone control.
RTC Speed Test differs from previous environment-specific and in-lab studies in its much larger scale and number of data points.
Although we do not target a particular network technology, our global deployment spans cellular, LEO satellite, cable, and fiber networks across different ISPs and geographies.

\parahead{Lightweight Internet Measurement Tools}
Popular speed test tools like Speedtest.net~\cite{speedtestnet} and Fast.com~\cite{fastcom} show that lightweight, self-contained measurements can reach enormous scale across diverse access networks.
But these tools measure aggregate throughput for bulk-transfer workloads, typically 15--20 saturating TCP flows~\cite{narayanan:5g-in-wild}, and offer no control over the workload, so their results say little about fine-grained RTC performance or the network behavior that governs it.
Closer to our work, Pocovi et al.~\cite{pocovi:real-time-measurement-framework} developed a measurement tool for one-way delay in cellular networks, with configurable probe streams and emphasizing tail latency.
Their probes follow open-loop schedules, however, so they cannot reproduce the interactions between RTC congestion control and the network that determine RTC performance, nor quantify application-level QoE.
RTC Speed Test aims to combine the deployability of all the above tools with closed-loop RTC traffic generation and RTC-relevant metrics.

\section{Discussion}
\label{sec:discussion}

\parahead{Limitations}
RTC Speed Test and our current prototype have some limitations, some of which we plan to address in the future.
First, RTC Speed Test does not represent every RTC application.
Some observed behavior depends on encoder choices, such as forward error correction (FEC), which our system does not currently implement, so applications that use FEC to repair loss may respond to loss differently from the retransmission-only behavior we measure.
In general, libwebrtc's parameters are tunable and other implementations can optimize for different objectives, so WebRTC-based systems may differ from one another.
Our system closely follows Chromium's GCC implementation and reproduces its behavior on identical feedback traces and actual video-conferencing sessions (\S\ref{sec:speed-test}).
Second, the current version sends no audio packets, so it does not capture how audio shares capacity and delay with video, although audio generally tolerates loss better than video because it has fewer inter-frame dependencies.
Third, we limit the sending rate to 4\,Mbps, which is within the typical range of a single video and audio stream~\cite{macmillan:perf-video-conferencing}, but meetings with many participants may need higher downstream rates.
Finally, our probes typically connect over a wired link, so measurements exclude the Wi-Fi last hop, which can add delay variation in the home.

\parahead{Future Work}
We mostly demonstrate the usefulness of RTC Speed Test for researchers, yet our motivation started from a user perspective: is my network sufficient for an important upcoming video call?
We plan to make RTC Speed Test available on the web, as modern web technologies (e.g., WebAssembly and WebTransport) allow implementing our system in the browser.
A public speed test could crowd-source measurements at an even larger scale and collect finer-grained context from users, such as whether they use Wi-Fi, their environment, and their advertised Internet speed.

Beyond end users, RTC Speed Test lays the measurement-system foundation for autonomous, AI-driven discovery~\cite{doe:genesis-mission} of RTC performance pathologies.
Because it is configurable, runs unattended, and reports quality metrics after each test, it can serve as the experiment step in a closed control loop.
Specifically, a reinforcement-learning agent could select the next configuration, use the measured QoE as its reward, and steer experiments toward conditions where performance degrades.
Such a self-driving measurement lab could explore the combinatorially large space of network conditions, protocol parameters, and access technologies more efficiently than fixed measurement schedules.

\section{Conclusion}
\label{sec:conclusion}

Speed tests measure bulk throughput and latency, but cannot show whether a network supports a real-time application such as a video conference.
Doing so today requires running the application itself, which is impractical for users and hard to scale for researchers.
We present RTC Speed Test, a lightweight tool that faithfully reproduces WebRTC's behavior with synthetic video traffic and estimates QoE from packet-level observations.
Our global, large-scale deployment reveals a long tail of poor RTC performance, especially on cellular and LEO networks.
RTC Speed Test thus lays the foundation for application-specific speed tests that help users assess their networks for specific applications, for large-scale, longitudinal measurements of RTC performance, and autonomous AI-driven experimentation.

\section*{Acknowledgments}
This material is based upon work supported by the National Science Foundation under grants CNS-2433915, AST-2232457, and CNS-2241818.

\bibliographystyle{ACM-Reference-Format}
\bibliography{rtc_speed_test}

\clearpage

\appendix
\section{Ethics}

We conducted this study in cooperation with our institution's general counsel and Institutional Review Board (IRB) to ensure that all data collection and analysis was conducted in accordance with applicable laws, including those related to privacy and data protection.
After review, the IRB determined that this study did not involve human subjects research and therefore did not require IRB approval.
Zoom API data used in this study were anonymized at the source using a one-way hash.
Before researchers accessed the data, it was inspected and sanitized by an authorized network operator to remove any personal information.
All aspects of the Zoom API study were carried out in accordance with the approvals obtained from our institution, including the IRB.

\section{Open Science}

\parahead{Artifacts and Reproducibility}
Upon acceptance, we will publicly share the source code of RTC Speed Test.
This includes scripts for packaging RTC Speed Test in containers and deployment scripts for cloud servers.
Finally, we will release Jupyter notebooks that show how to process and analyze RTC Speed Test results.
All code, scripts, and documentation will be available on GitHub, with README instructions that enable others to reproduce our results.

\parahead{Licensing}
We will release our artifacts under the Apache 2.0 license or an equivalent permissive open-source license.

\section{Generative AI}

\parahead{Research and development}
We used generative AI tools to support software development and custom scripts.
The authors used Claude Code Opus 5.5 as an AI-assisted development tool during implementation.

\parahead{Writing}
Generative AI tools (Claude and Grammarly) were used throughout the manuscript to improve grammar, clarity, and precision of expression.
These tools were applied solely to refine the presentation of the authors' original content.

\section{Zoom API Data Set}
\label{apx:zoom-api}

\noindent
The Zoom API data set used in this study was collected from our university campus.
Zoom's API~\cite{zoom-api} is made available to account administrators to access information about meetings, participants, and recordings.
We cooperated with our campus IT department to continuously collect this data which was then anonymized and aggregated to protect user privacy.
The data set contains information about 9,228 meetings that took place between February 1 and February 28, 2023.
The data only includes meetings that were hosted by our university's Zoom account and does not contain any information about external meetings, for example those hosted by other institutions or individual users.
The data includes quality data of the meetings, including video and audio quality metrics for each participant, sampled several times during each meeting.
In total, the data set includes 2,959,874 samples of quality data from 17,625 unique participants.

\section{End-to-End Validation Paths and Tuning}
\label{app:vali_extra}

\begin{figure}[!htb]
    \centering
    \includegraphics[width=\columnwidth]{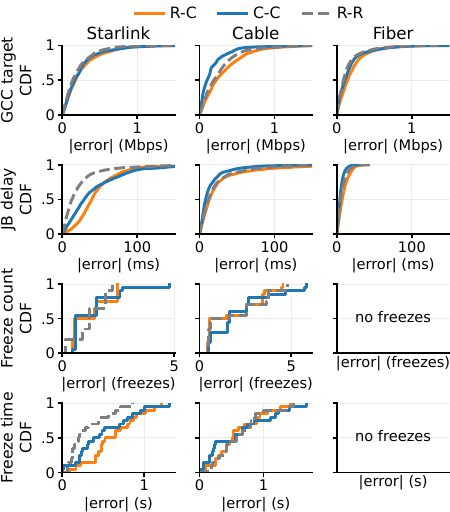}
    \caption{CDFs of absolute errors with the tuned RTC Speed Test (pacing 1.5, I-frame ratio 2), with 20 runs each on Starlink, Cable, and Fiber.}
    \label{fig:RTC_tuned}
\end{figure}

Table~\ref{tab:netem-paths} lists the five network paths used in the end-to-end validation (\S\ref{sec:faithfulness}).
On Fiber, our pacer sent frames more slowly than Chromium's, and our I-frames were larger.
To see if tuning helps, we tried a few values and increased the pacing factor from 1.1 to 1.5 and reduced the I-frame size ratio from 3.24 to 2, which came closest to Chromium.
Figure~\ref{fig:RTC_tuned} repeats the validation with these settings and hows lower jitter-buffer delay errors on Fiber (RMSE 11.0 vs.\ 29.2\,ms without tuning), while GCC target-rate errors remain higher than the C-C baseline on Cable.
We did not use these settings in our deployment, but these results suggest that further tuning may improve jitter-buffer accuracy.

\begin{table}[!htb]
    \small
    \centering
    \caption{Five network paths reconstructed from deployment traces
    and replayed with NetEm (updated every second).}
    \label{tab:netem-paths}
    \begin{tabular}{l l r r r r}
        \toprule
        Path & Dir. & \makecell{Delay\\(ms)}
        & \makecell{Rate$^{*}$\\(Mbps)}
        & \makecell{Jitter\\(ms)}
        & \makecell{Loss\\(\%)} \\
        \midrule
        Cellular 1 & Down   & 25.5 & 1.24 (0.53-2.00) & 15 & 0.00 \\
        Cellular 2   & Up   & 19.0 & 1.28 (0.79-3.28) & 12  & 0.01 \\
        Starlink      & Up & 10.5 & 2.43 (1.25-4.17) & 9  & 0.76 \\
        Cable      & Down & 88.0 & 3.35 (2.45-4.17) & 1  & 0.43 \\
        Fiber      & Down & 11.5 & 1.93 (0.95-2.86) & 0  & 0.00 \\
        \bottomrule
        \addlinespace[2pt]
        \multicolumn{6}{@{}l}{\footnotesize $^{*}$ Rate: median (p10-p90).}
    \end{tabular}
\end{table}

\FloatBarrier

\section{Uplink vs. Downlink}
\label{apx:uplink-downlink}

\begin{figure}[!htb]
    \centering
    \includegraphics[width=0.8\columnwidth]{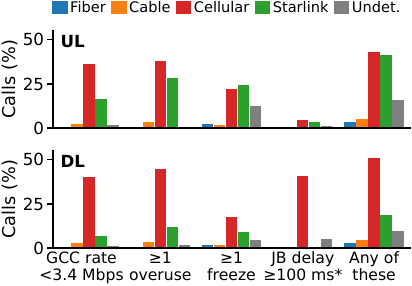}
    \caption{Share of calls with each degradation by access type, UL and DL.}
    \label{fig:q2_degradation_ud}
\end{figure}

\begin{figure}[!htb]
    \centering
    \includegraphics[width=\columnwidth]{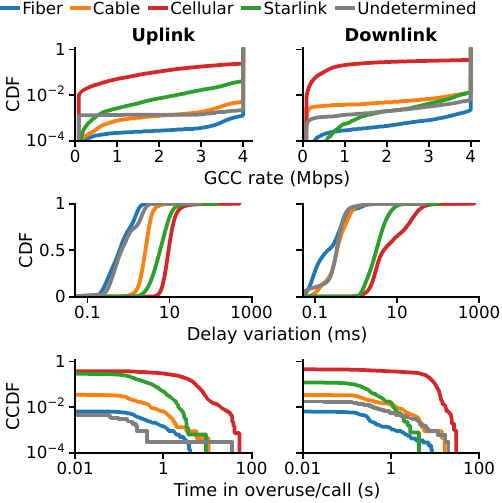}
    \caption{GCC by access type, UL and DL: target rate and delay variation per second, and time in overuse per call.}
    \label{fig:q2_gcc_ud}
\end{figure}

\begin{figure*}[t]
    \centering
    \begin{subfigure}[t]{0.725\textwidth}
        \vspace{0pt}
        \centering
        \includegraphics[scale=0.95]{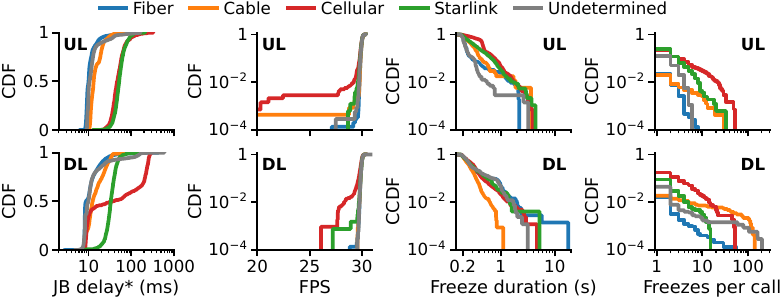}
        \caption{Video QoE.}
        \label{fig:q2_video_ud}
    \end{subfigure}
    \hfill
    \begin{subfigure}[t]{0.245\textwidth}
        \vspace{0pt}
        \centering
        \includegraphics[scale=0.95]{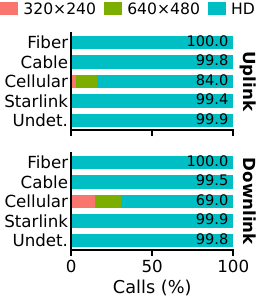}
        \caption{Predicted resolution.}
        \label{fig:q2_resolution_ud}
    \end{subfigure}
    \caption{UL and DL by access type.
        (a) Video QoE: mean jitter-buffer delay and frame rate per call, freeze duration, and freezes per call.
        (b) Predicted resolution per call; the number is the HD share (\%).}
    \label{fig:q2_video_res_ud}
\end{figure*}

\begin{figure}[!htb]
    \centering
    \includegraphics[width=\columnwidth]{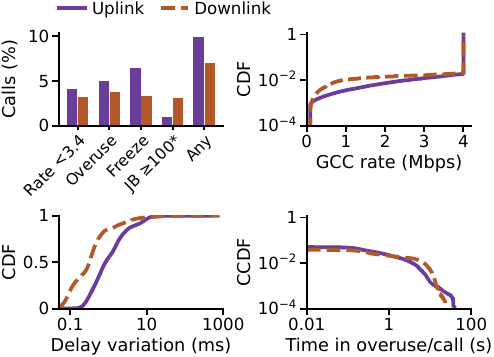}
    \caption{Calls with each degradation, and GCC target rate, delay variation, and time in overuse, UL vs.\ DL (all calls).}
    \label{fig:q3_degradation}
\end{figure}

\begin{figure}[!htb]
    \centering
    \includegraphics[width=\columnwidth]{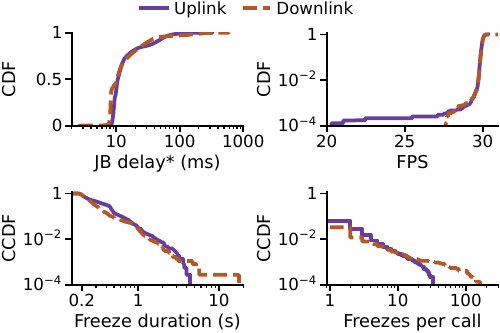}
    \caption{Video QoE, UL vs.\ DL (all calls).}
    \label{fig:q3_summary_video_ud}
\end{figure}

Figures~\ref{fig:q2_degradation_ud}--\ref{fig:q2_video_res_ud} split each access type into uplink (UL) and downlink (DL).
Figures~\ref{fig:q3_degradation} and~\ref{fig:q3_summary_video_ud} compare the two directions over all calls.

\section{Time to First Degradation}
\label{apx:test-duration}

\begin{figure}[!hb]
    \centering
    \includegraphics[width=\columnwidth]{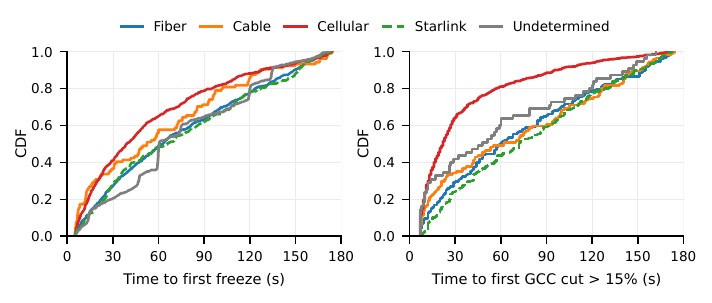}
    \caption{CDF of time to the first video freeze (left) and first GCC target rate reduction greater than 15\% (right), by access type. The first 5 s are excluded.}
    \label{fig:q6_first_event}
\end{figure}

Figure~\ref{fig:q6_first_event} shows when the first freeze and the first large rate reduction happen in a call.

\FloatBarrier

\end{document}